\documentclass[%
 reprint,
 amsmath,amssymb,
 aps,
]{revtex4-2}

\usepackage{graphicx}
\usepackage{dcolumn}
\usepackage{bm}
\usepackage{xcolor}
\usepackage{comment}

\begin{document}

\preprint{APS/123-QED}

\title{Localization of exciton-polaritons in topological honeycomb lattices with disorder}

\author{Maximilian Nürmberger$^{1,2}$}
\author{Xuekai Ma$^{1}$}%
\author{Yaroslav V. Kartashov$^{3}$}%
\author{Stefan Schumacher$^{1,2,4}$}
 \email{stefan.schumacher@uni-paderborn.de}
\affiliation{%
 $^{1}$Department of Physics and CeOPP, Paderborn University, D-33098 Paderborn, Germany \\
$^{2}$Institute for Photonic Quantum Systems (PhoQS), Paderborn University, D-33098 Paderborn, Germany \\
$^{3}$Institute of Spectroscopy, Russian Academy of Sciences, Troitsk, Moscow Region 142190, Russia \\
$^{4}$Wyant College of Optical Sciences, University of Arizona, Tucson, AZ 85721, USA
}%

\date{\today}

\begin{abstract}
Anderson localization has been widely studied in topologically trivial optical systems but is less understood in systems with nontrivial topology. Here, we numerically investigate disorder-induced localization and edge transport of exciton-polaritons in topological honeycomb lattices in the presence of Zeeman splitting and spin–orbit coupling. Random variations in lattice potential depths reduce the spatial extension of eigenstates and progressively obscure the spectral separation of edge states. Rashba-Dresselhaus spin-orbit coupling alone leaves the localization behavior unchanged, whereas its combination with TE-TM splitting enhances confinement in the parameter range studied. Time-dependent simulations show directional edge propagation at weaker disorder and its suppression at stronger disorder, which is accompanied by the reduction of the forbidden energy gap in the spectrum of our finite system. These results characterize a crossover from extended unidirectional edge modes to disorder-dominated localized states in finite polariton lattices.
\end{abstract}

\maketitle

\section{\label{sec:Introduction}Introduction}
Localized optical modes provide a method to trap, guide, and control light on small scales, making them valuable for integrated photonic devices and quantum technologies. Intriguing localized states include solitary waves in nonlinear media~\cite{kivshar2003optical,Ma2026VorticesSolitons}, bound states in the continuum (BICs)~\cite{hsu2016bound,10.1063/5.0322647}, topological edge states~\cite{khanikaev2013photonic}, and linear Anderson modes in disordered systems~\cite{lahini2008anderson, Kartashov:13, segev2013anderson}, which have been widely investigated in various photonic systems. These localized modes may arise from different physical mechanisms, but study of the interplay between these mechanisms is of considerable practical and fundamental interest. In particular, while the impact of disorder on dynamics of topologically trivial systems is rather well understood, the influence of disorder on modes in topologically nontrivial systems is still under active investigation. Topological edge states, especially unidirectional ones, are known to be resistant to disorder, but the fundamental question about the limits of this resilience is still open.

Optical microcavities provide a perfect platform for studying strong light-matter interaction. In semiconductor planar microcavities, excitons and cavity photons can strongly couple with each other, forming quasiparticles, i.e., exciton-polaritons. The hybrid nature of exciton-polaritons allows them to combine the advantages of their constituent components and to be manipulated by both optical and electrical methods. Optical excitation can generate nonlinear states such as solitons and quantized vortices in polariton condensates~\cite{PhysRevLett.102.153904,PhysRevLett.111.146401,lagoudakis2008quantized,Ma2020VortexSwitching,Ma2026VorticesSolitons}. The microcavity can be patterned to create in-plane photonic potentials that confine polaritons~\cite{schneider2017exciton}. Topological exciton-polariton states have been studied in a range of lattice geometries, including Su–Schrieffer–Heeger (SSH) chains~\cite{PhysRevLett.116.046402, st2017lasing,su2021optical, pieczarka2021topological, harder2021coherent, georgakilas2025situ, zhao2025observation,rhs6-7mmk} and honeycomb lattices~\cite{milicevic2015edge, kartashov2016modulational, PhysRevLett.119.253904, PhysRevLett.122.083902, klembt2018exciton}. Higher-order topological corner states have been predicted in two-dimensional SSH lattices~\cite{wu2023higher,10.1021/acsphotonics.4c00268,Schneider2024EdgeCorner}. In honeycomb polariton lattices, a magnetic field breaks time-reversal symmetry through Zeeman splitting. Together with the spin–orbit coupling (SOC) induced by the intrinsic TE–TM splitting of the cavity modes, this opens a topological gap that supports unidirectional edge states~\cite{klembt2018exciton}. Rashba–Dresselhaus SOC has been realized in liquid-crystal optical cavities~\cite{rechcinska2019engineering}. In perovskite microcavities, it has been shown to affect condensate polarization and spin-dependent polariton propagation ~\cite{spencer2021spin, li2022manipulating, liang2024polariton, 10.1021/acs.nanolett.6c00048}. Such photonic SOC has also been studied in organic microcavities~\cite{long2026photonic}.

Fabrication imperfections such as quantum-well interface roughness and fluctuations in cavity thickness produce spatial variations in the effective potential experienced by exciton polaritons in semiconductor microcavities~\cite{Savona_2007}. This disorder can scatter polaritons and modify their transport~\cite{PhysRevLett.88.047401,PhysRevB.108.104202}. Under suitable conditions, it can also lead to spatial localization~\cite{PhysRevLett.100.170401,Sturges2019Anderson}. The underlying fundamental phenomenon of Anderson localization arising in disordered systems~\cite{lahini2008anderson, segev2013anderson} employs the fact that the interference between multiply scattered waves in disordered environment can suppress transport and confine excitations. It provides a fundamental framework for understanding wave propagation in disordered media and, importantly, it can be exploited to substantially enhance light–matter interactions. However, the impact of disorder on topological edge currents in polariton systems remains practically unexplored.

In this work, we numerically study the localization of polariton condensates in disordered honeycomb lattices with a finite size. The disorder is introduced into the depths of the wells forming a polariton potential landscape, while the positions of the wells (or lattice sites) are not affected, retaining the perfect honeycomb arrangement of the sites. Without disorder, a clear bandgap can be recognized that contains in-gap edge states, while it shrinks as the disorder becomes prominent. Simultaneously, localized eigenstates emerge in the system, whose localization increases with increasing disorder strength. The localization of the eigenstates is basically independent of Rashba-Dresselhaus SOC strength, whereas the coexistence of TE-TM splitting and Rashba-Dresselhaus SOC improves localization of such states. Due to the reduction of the total bandgap with increasing disorder level, the group velocity of edge currents also decreased. The robust topological protection collapses when the disorder exceeds a threshold value, that leads to the bandgap closure and disappearance of the edge currents.

\section{\label{sec:TheoModel}Theoretical Model}
Within a mean-field description, the dynamics of polariton condensates in semiconductor microcavities can be modeled using a driven-dissipative Gross–Pitaevskii (GP) equation:

\begin{widetext}
\begin{align}
    i\hbar\partial_t\Psi_\pm(\mathbf{r},t)
    &=
    \Big[
        \hat{H}
        - i\hbar\frac{\gamma_c}{2}
        + g_c\big|\Psi_\pm\big|^2
        + g_x\big|\Psi_\mp\big|^2
        \pm\Omega
        + V(\mathbf{r})
        + \hat{H}_\textrm{RD}^\pm
    \Big]\Psi_\pm
    + \hat{H}_\textrm{TETM}^\pm\Psi_\mp
    + E_\pm(\mathbf{r},t),
    \label{eqn:GP_model}
    \\
    \hat{H}
    &=
    -\frac{\hbar^2}{2m_{\mathrm{eff}}}\nabla^2,
    \qquad
    \hat{H}_\textrm{TETM}^\pm
    =
    \Delta_{\mathrm{LT}}
    \big(i\partial_x\pm\partial_y\big)^2,
    \qquad
    \hat{H}_\textrm{RD}^\pm
    =
    \pm 2i\alpha\partial_x.
    \notag
\end{align}
\end{widetext}

Here, \(\Psi_\pm(\mathbf r,t)\) denotes the macroscopic wave function of the condensate components in the left- and right-circular polarization basis. For conciseness, the spatial and temporal arguments are omitted on the right-hand side of the equation. The operator \(\hat H\) is the free-particle kinetic-energy operator. Unless stated otherwise, the effective polariton mass is set to \(m_{\mathrm{eff}}=10^{-4}m_e\), where \(m_e\) denotes the free-electron mass. Polariton losses are described by the decay rate \(\gamma_c\). The parameters \(g_c\) and \(g_x\) denote the interaction strengths between co- and cross-circularly polarized polaritons, respectively. The term \(\pm\Omega\) accounts for the Zeeman-induced energy shifts of the two circularly polarized components. Unless stated otherwise, all calculations are performed using \(\Omega=0.5~\mathrm{meV}\), corresponding to a total Zeeman splitting of \(2\Omega=1.0~\mathrm{meV}\). The external potential \(V(\mathbf r)\), defined below, describes the finite honeycomb lattice, while \(E_\pm(\mathbf r,t)\) represents the coherent resonant pump.

Two types of spin–orbit coupling are included in the model. The first originates from TE–TM splitting, which is intrinsic to planar semiconductor microcavities and results from polarization-dependent optical boundary conditions, including different penetration depths into the distributed Bragg reflectors. These differences give rise to distinct TE and TM dispersions. In the circular-polarization basis, this contribution couples the two condensate components and is described by the operator \(\hat H_{\mathrm{TETM}}^\pm\), where \(\Delta_{\mathrm{LT}}\) determines the strength of the TE–TM splitting. The second contribution is an effective Rashba–Dresselhaus SOC described by \(\hat H_{\mathrm{RD}}^\pm\), whose real-space form is obtained from the corresponding momentum-space Hamiltonian. The parameter \(\alpha\) determines the strength of this coupling. The values of \(\Delta_{\mathrm{LT}}\) and \(\alpha\) are varied between simulations and are specified for each parameter set in the corresponding discussion of the results.

\begin{figure}
    \centering
    \includegraphics[width=1\linewidth]{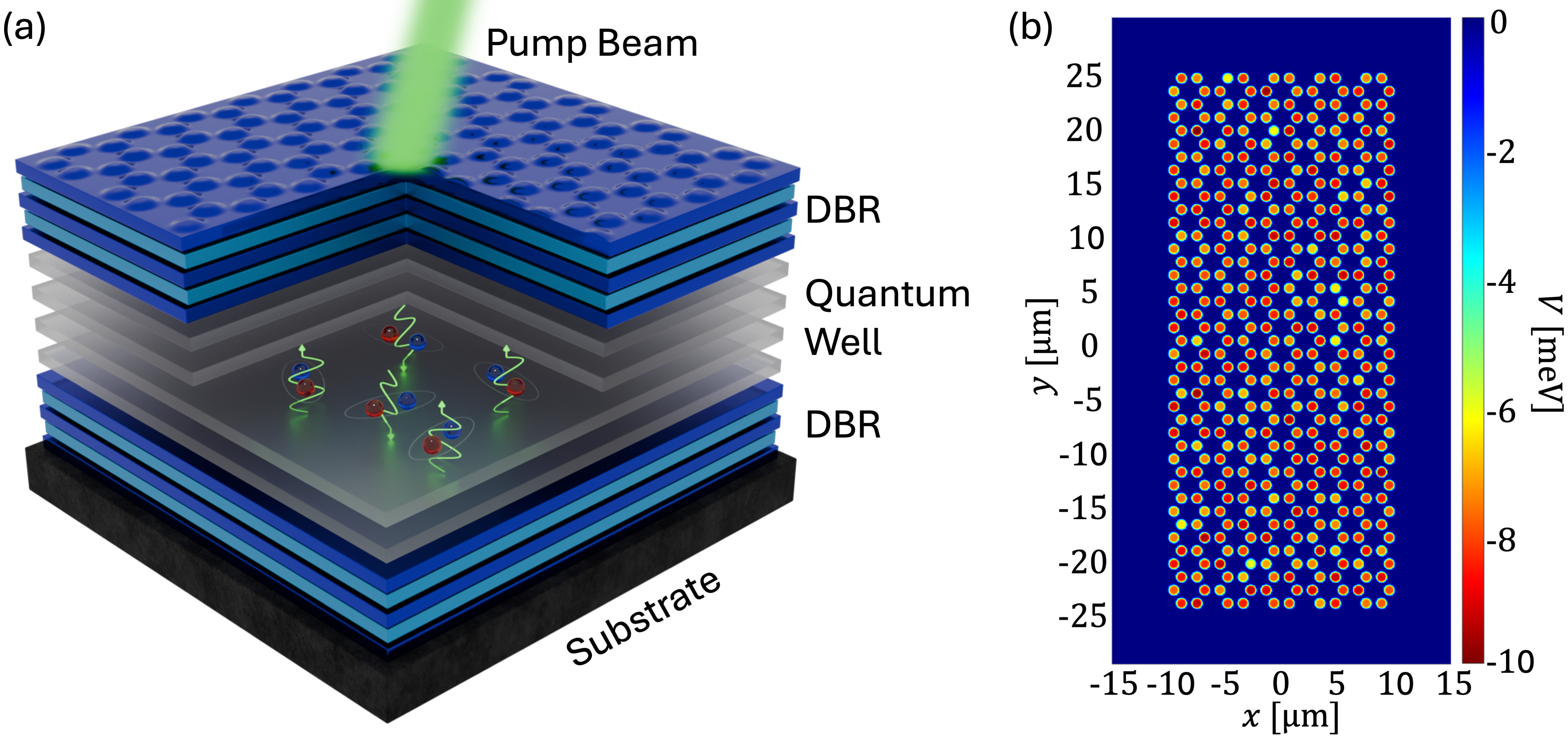}
    \caption{(a) Semiconductor microcavity with hexagonal honeycomb lattice structure used for exciton-polariton condensation. (b) Potential structure with depth $p=-8~\mathrm{meV}$ and disorder of $\delta = 2~\mathrm{meV}$.}
    \label{fig:skizze}
\end{figure}

Spatial modulation of the cavity structure, for example by patterning one of the distributed Bragg reflectors, modifies the energy of the cavity-photon mode and thereby enables engineering of the effective potential landscapes and artificial lattices for polaritons~\cite{schneider2017exciton}. Here, we consider a finite honeycomb lattice with a rectangular outer geometry. The lattice consists of circular potential wells described by
\begin{equation}
    V(\mathbf{r})
    =
    \sum_i
    \left(p+\delta_i\right)
    \exp\left[
        -\left(
            \frac{\Delta x_i^2+\Delta y_i^2}{r^2}
        \right)^5
    \right],
    \label{eqn:Pot}
\end{equation}
where $\Delta x_i=x-x_i$, $\Delta y_i=y-y_i$, and $(x_i,y_i)$ denotes the center of the $i$-th lattice site. The sites are arranged in a honeycomb geometry with a nearest-neighbor distance of $d=1.4~\mu\mathrm{m}$. The parameter $r=0.5~\mu\mathrm{m}$ sets the $e^{-1}$ radius of each super-Gaussian potential well. The typical strength of potential is taken here as $p=-8~\mathrm{meV}$ in the absence of disorder (it is negative meaning that potential wells are created).

Disorder is introduced through the site-dependent energy shift $\delta_i$, which modifies the depth of the $i$-th potential well. For each realization, independent random values $\xi_i$ are initially drawn from a standard normal distribution and subsequently mapped onto the interval $[-\delta,\delta]$ according to
\begin{equation}
    \delta_i
    =
    \delta\left[
    1-2\frac{\xi_i-\xi_{\min}}
    {\xi_{\max}-\xi_{\min}}
    \right],
    \label{eqn:disorder}
\end{equation}
where $\xi_{\min}$ and $\xi_{\max}$ denote the minimum and maximum values of the realization, respectively. The parameter $\delta$ therefore specifies the maximum absolute disorder-induced energy shift. The disorder strengths considered throughout this work satisfy $\delta<8~\mathrm{meV}$, ensuring that $p+\delta_i<0$ and that all lattice sites remain potential wells. The finite structure spans 41 rows in the $y$ direction and contains 5 honeycomb cells in the $x$ direction, see representative profile in Fig.~\ref{fig:skizze}(b).

\section{\label{sec:results}Localization of linear eigenstates}
\begin{figure}[b]
        \centering
        \includegraphics[width=\linewidth]
        {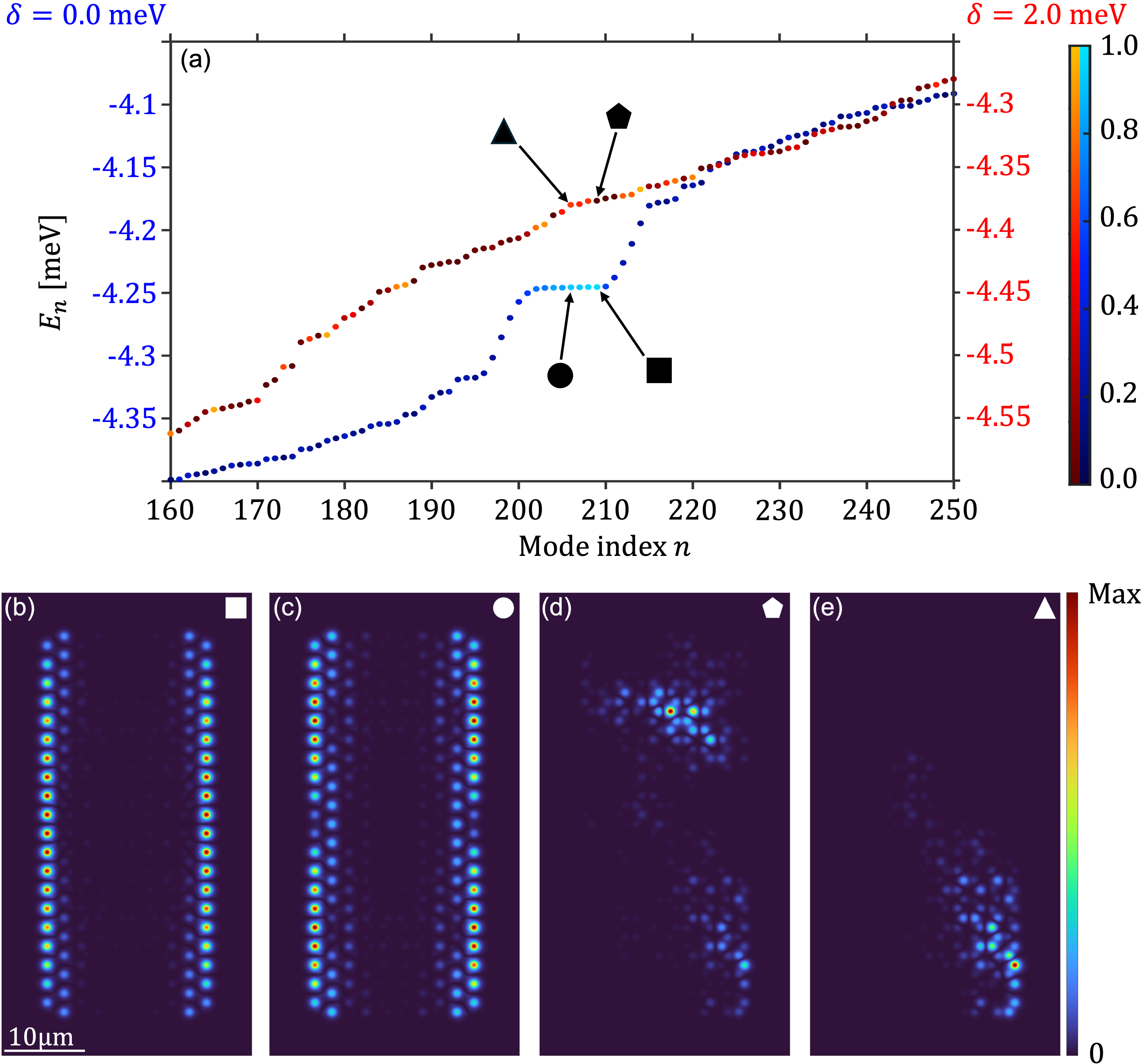}
        \caption{%
            eigenspectrum and selected eigenstate density profiles in the absence of TE-TM splitting. Panel (a) shows a plot of the eigenenergies plottet over the mode index $n$for disorder
            strengths of $0$ (blue) and $2~\mathrm{meV}$ (red). The spatial densities of the states with index $n=206$ and $n=209$ are displayed as representative examples in panels (b,c) and (d,e) for cases without disorder ($\delta=0$ meV) and with disorder ($\delta=2$ meV), respectively.
        }
        \label{fig:EWs_EVs_noTETM}
    \end{figure}

To determine the stationary eigenmodes of the linear conservative system, we neglect polariton decay, coherent driving, and nonlinear interactions in Eq.~(\ref{eqn:GP_model}), corresponding to $\gamma_c=g_c=g_x=0$ and $E_\pm(\mathbf r,t)=0$. We then employ the time-harmonic ansatz
\begin{equation}
    \Psi_{\pm,n}(\mathbf r,t)
    =
    u_{\pm,n}(\mathbf r)e^{-i\omega_n t},
\end{equation}
where $n$ labels the index of the eigenmode, while $\omega_n$ is the eigenfrequency. Substituting Eq.~(4) into Eq.~(\ref{eqn:GP_model}) and neglecting the common time-dependent factor yield the eigenvalue problem
\begin{widetext}
\begin{equation}
    \hbar\omega_n
    \begin{pmatrix}
        u_{+,n}(\mathbf r)\\
        u_{-,n}(\mathbf r)
    \end{pmatrix}
    =
    \begin{pmatrix}
        \hat H+\Omega+V(\mathbf r)+\hat H_{\mathrm{RD}}^+
        &
        \hat H_{\mathrm{TETM}}^+
        \\
        \hat H_{\mathrm{TETM}}^-
        &
        \hat H-\Omega+V(\mathbf r)+\hat H_{\mathrm{RD}}^-
    \end{pmatrix}
    \begin{pmatrix}
        u_{+,n}(\mathbf r)\\
        u_{-,n}(\mathbf r)
    \end{pmatrix}.
    \label{eqn:eigenvalue_problem}
\end{equation}
\end{widetext}
For the simplest case when both the TE-TM and Rashba-Dresselhaus SOC are absent, i.e. when $\Delta_{\mathrm{LT}}=0$ and $\alpha_{\mathrm{RD}}=0$, the results are shown in Fig.~\ref{fig:EWs_EVs_noTETM}. The blue curve in Fig.~\ref{fig:EWs_EVs_noTETM}(a) shows the eigenspectrum ($E_n=\hbar \omega_n$ versus $n$) without disorder. Between the eigenstates $n=196$ and $n=215$, the spectrum exhibits two comparatively steep energy intervals separated by a region of reduced level spacing. Inspection of the corresponding eigenstate densities reveals that several states within this spectral region exhibit pronounced density accumulation near the left and right edges of the lattice. Representative examples are states $n=206$ and $n=209$, marked by the square and the circle, respectively, and shown in Fig.~\ref{fig:EWs_EVs_noTETM}(b) and (c). Within the considered interval, this edge-enhanced density distribution is observed for states $202$-$209$, whereas the remaining states display qualitatively different, extended spatial profiles. 

    \begin{figure}[b]
        \centering
        \includegraphics[width=\linewidth]
        {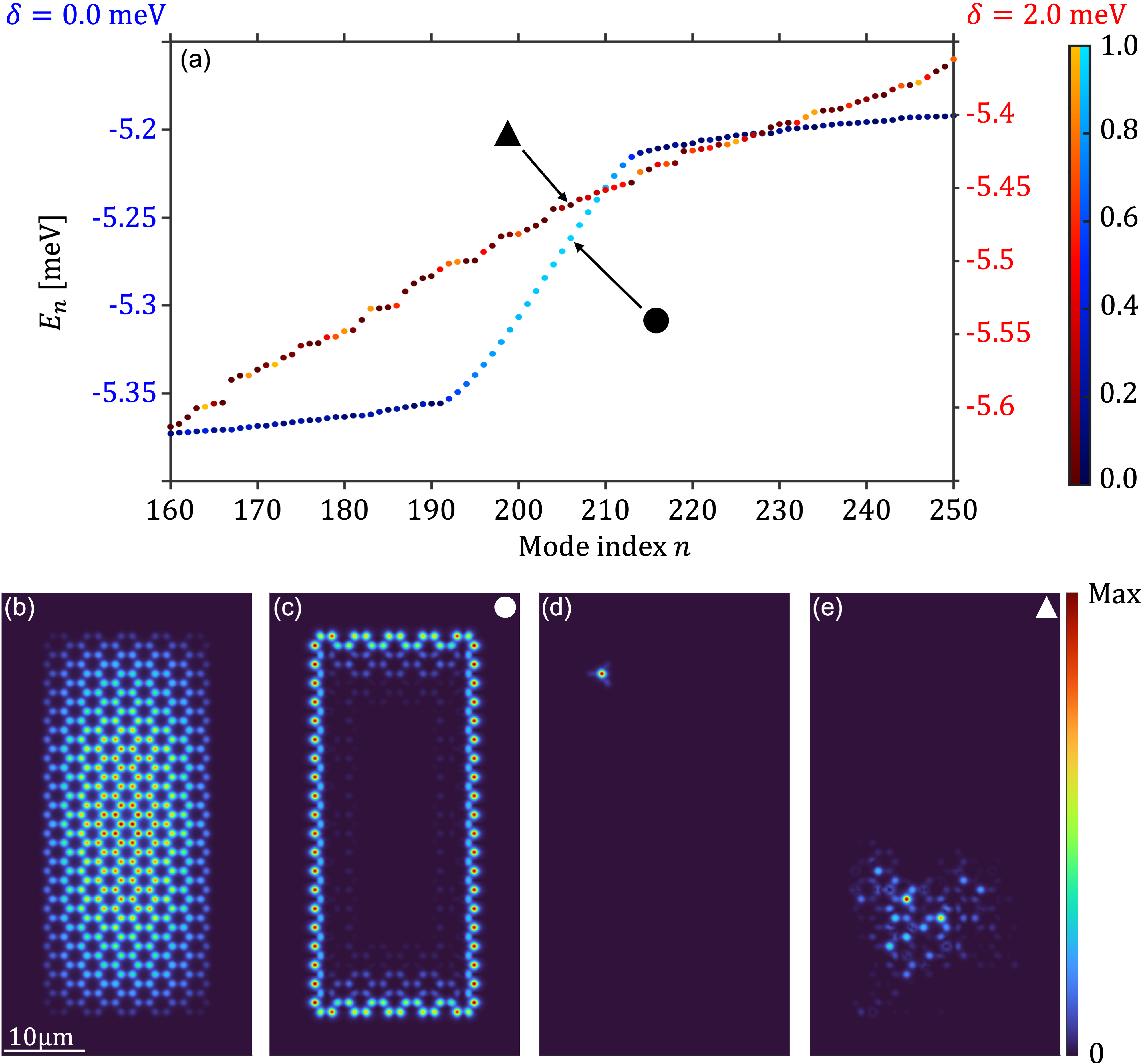}
        \caption{%
            eigenspectrum and selected eigenstate density profiles for a TE-TM splitting strength of $\Delta_{\mathrm{LT}}=0.3~\mathrm{meV\mu m^2}$. Panel (a) shows eigen-energies vs mode index $n$ for disorder strength of $0$ (blue) and $2~\mathrm{meV}$ (red). The spatial density profiles of the states with indices $n=1$ and $n=206$ are displayed as representative examples in panels (b,c) and (d,e) for cases without disorder ($\delta=0$ meV) and with disorder ($\delta=2$ meV), respectively.
        }
        \label{fig:EWs_EVs_03TETM}
    \end{figure}

Upon introducing disorder with a characteristic strength of $2.0~\mathrm{meV}$, the spatial structure of these states changes substantially. The disorder-modified densities of states $n=206$ and $n=209$ are shown in panels (d) and (e) of Fig.~\ref{fig:EWs_EVs_noTETM} and are marked by the pentagon and the triangle, respectively. In the presence of disorder, the states with these indices become localized, but the density remains distributed over a finite region surrounding the dominant peak rather than being confined to a single lattice site. The corresponding eigen-energies in the presence of disorder are shown by the red curve in Fig.~\ref{fig:EWs_EVs_noTETM}(a). Disorder substantially modifies the local level spacings and suppresses the pronounced plateau-like structure observed in the disorder-free spectrum. Over the displayed energy interval, the resulting eigen-energies $E_n$ increase more or less uniformly with increasing eigenstate index $n$.

Introducing Rashba-Dresselhaus SOC does not qualitatively alter the features discussed above within the parameter range considered here. By contrast, the inclusion of TE-TM splitting leads to pronounced changes in both the eigenspectrum and the spatial structure of the corresponding eigenstates. Figure~\ref{fig:EWs_EVs_03TETM} shows the results obtained for a TE-TM splitting strength of $\Delta_{\mathrm{LT}}=0.3~\mathrm{meV\mu m^2}$. The eigen-energies of modes supported by the structure in the absence of disorder are shown in blue, whereas the red curve corresponds to a disorder strength of $\delta=2.0~\mathrm{meV}$ in Fig.~\ref{fig:EWs_EVs_03TETM}(a). Compared with the case without TE-TM splitting, the disorder-free spectrum exhibits a qualitatively different structure. In particular, the plateau-like region previously observed near states $202$-$206$ is replaced by wide interval in which the eigen-energy increases comparatively rapidly with the eigenstate index $n$. The level spacings on either side of this interval are smaller than those found in the corresponding spectrum without TE-TM splitting.

For nonzero $\Delta_{\mathrm{LT}}$ the lowest-energy eigenstate ($n=1$), see Fig.~\ref{fig:EWs_EVs_03TETM}(b), resembles the corresponding state obtained for $\Delta_{\mathrm{LT}}=0$. The spatial profile of state $n=206$, however, is substantially modified. Its density is enhanced not only near the left and right boundaries, but also along the upper and lower boundaries of the finite lattice due to the topological nature of this state. Indeed, the eigen-energy of this state $E_n$ clearly falls into topological gap opened in the spectrum under combined action of the Zeeman splitting and TE-TM splitting [it approximately corresponds to energy interval with steepest variation of $E_n(n)$]. Although such edge-localized modes remain comparatively robust against isolated defects, spatially extended disorder with sufficiently large amplitude $\delta$ can substantially modify their structure. This behavior is illustrated in Fig.~\ref{fig:EWs_EVs_03TETM}(e). This state, corresponding to the triangle in Fig.~\ref{fig:EWs_EVs_03TETM}(a), has the same modal index $n=206$ as the edge state depicted in Fig.~\ref{fig:EWs_EVs_03TETM}(c). However, now it is localized in the bulk of the structure and similarly to the corresponding disorder-localized states obtained in the absence of TE-TM splitting (shown in Fig.~\ref{fig:EWs_EVs_noTETM}) it features density distribution concentrated around a single dominant maximum, while retaining a broader spatial distribution in the surrounding region.

\begin{figure*}[t]
    \centering
    \includegraphics[width=\linewidth]
    {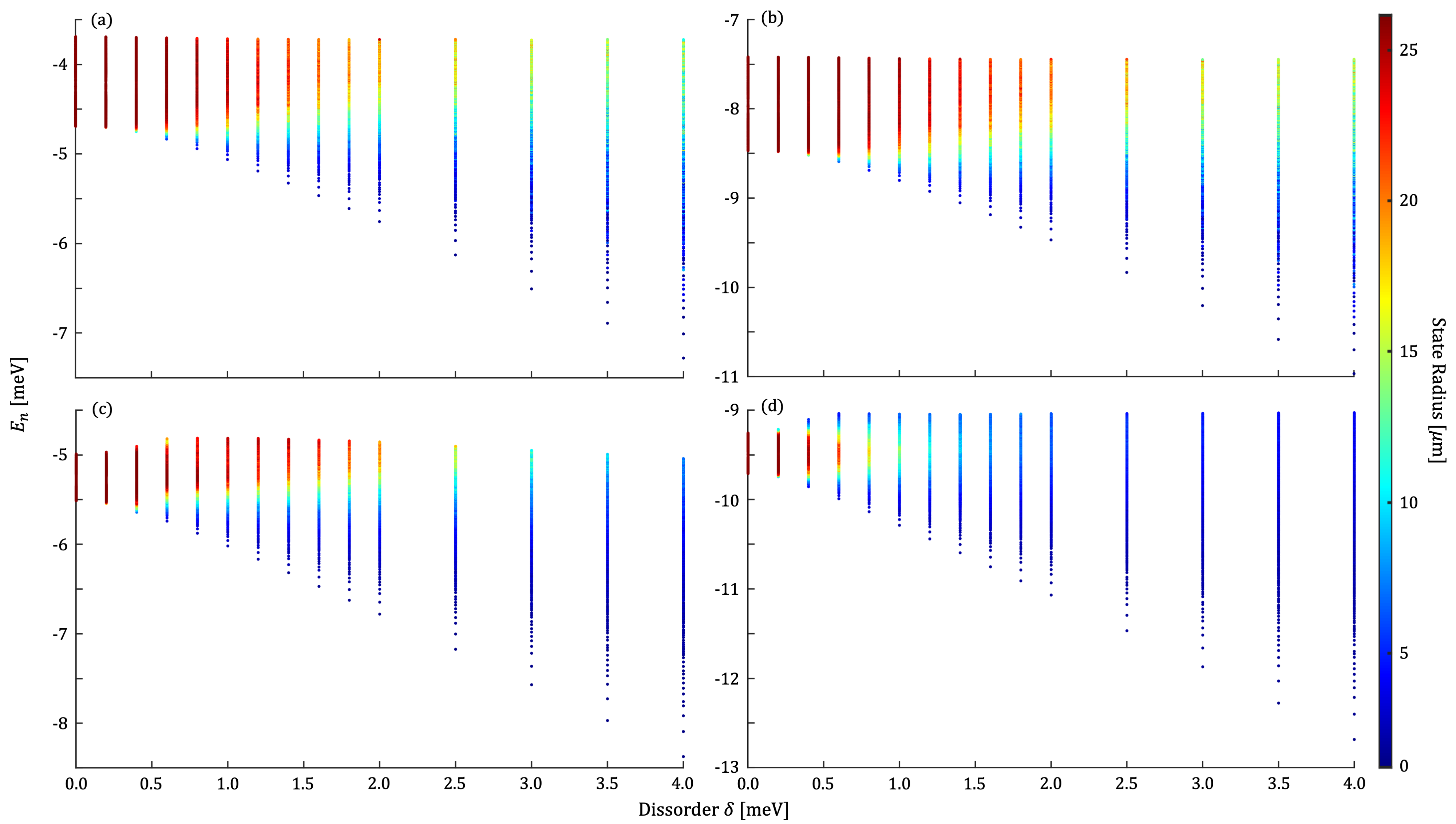}
    \caption{%
        Eigen-energies of the lowest 410 states as functions of disorder strength. The color scale represents the spatial extent of the corresponding eigenstates (state radius). Results are shown for (a)~$\Delta_{\mathrm{LT}}=0$ and $\alpha_{\mathrm{RD}}=0$, (b)~$\Delta_{\mathrm{LT}}=0$ and $\alpha_{\mathrm{RD}}=2.5~\mathrm{meV\mu m}$, (c)~$\Delta_{\mathrm{LT}}=0.3~\mathrm{meV\mu m^2}$ and $\alpha_{\mathrm{RD}}=0$, and (d)~$\Delta_{\mathrm{LT}}=0.3~\mathrm{meV\mu m^2}$ and $\alpha_{\mathrm{RD}}=2.5~\mathrm{meV\mu m}$.
    }
    \label{fig:Radius}
\end{figure*}

The lowest-energy eigenstate in Fig.~\ref{fig:EWs_EVs_03TETM}(d) exhibits a much more pronounced spatial localization. This observation suggests that for the particular disorder realization and parameter set considered here, low-energy states may be more susceptible to disorder-induced localization than states at higher energies (in particular, edge ones). A systematic analysis over multiple eigenstates and disorder realizations is required to establish a general energy dependence of the localization strength.

The disorder-induced modification of the spatial profiles is accompanied by a pronounced restructuring of the eigenspectrum. As shown in Figs.~\ref{fig:EWs_EVs_noTETM}(a) and ~\ref{fig:EWs_EVs_03TETM}(a), the characteristic spectral feature associated with the edge-localized states becomes progressively less distinct as the disorder strength is increased. At sufficiently strong disorder, the corresponding states can no longer be clearly separated from the surrounding disorder-localized modes. These results indicate that disorder gradually spoils near-edge localization, fragments edge states, and moves them to the bulk of the structure (or couples them with bulk modes) in the present finite system.

To investigate how disorder and SOC affect the spatial localization of the eigenstates, we introduce a measure of their spatial extent. For each eigenstate, we first identify all local maxima of the density of wavefunction that exceed the threshold

\begin{equation}
    |u_-(\mathbf{r})|^2
    >
    0.01\max_{\mathbf{r}}
    |u_-(\mathbf{r})|^2.
\end{equation}

Since $|u_-(\mathbf{r})|^2$ exceeds $|u_+(\mathbf{r})|^2$ by at least one order of magnitude, we retain only the dominant component in the radius analysis. The state radius is then defined as one half of the largest Euclidean distance between any two maxima satisfying this criterion,

\begin{equation}
    R_n
    =
    \frac{1}{2}
    \max_{\mathbf{r}_i,\mathbf{r}_j\in\mathcal{M}_n}
    \left|\mathbf{r}_i-\mathbf{r}_j\right|,
    \label{eqn:state_radius}
\end{equation}

where $\mathcal{M}_n$ denotes the set of selected maxima of the $n$-th eigenstate. A small value of $R_n$ therefore indicates that the significant peaks of the corresponding eigenfunction are confined to a comparatively small spatial region.

This quantity was evaluated for all modes with mode index $n < 410$ over a range of disorder strengths from $0$ to $4.0~\mathrm{meV}$. For Fig.~\ref{fig:Radius} we consider different strengths of TE-TM splitting $\Delta_{\mathrm{LT}}\in\{0,0.3\}~\mathrm{meV\mu m^2}$ and Rashba-Dresselhaus coupling $\alpha_{\mathrm{RD}}\in\{0,2.5\}~\mathrm{meV\mu m}$. In each panel, the eigenenergies are plotted as a function of the disorder strength, while the color scale represents the radius $R_n$ of the corresponding eigenstate. For each parameter set a set of $50$ independent calculations was averaged to account for different disorder realizations. For all four parameter sets, the low-energy states exhibit the most pronounced reduction in their spatial extent at small disorder strengths in comparison with states located in the central part of the spectrum (the minimal state radius is typically achieved near the lower boundary of the spectrum). At the same time, increasing disorder strength broadens the overall eigen-energy distribution: the lower-energy levels shift toward smaller energies, whereas the high-energy levels only slightly shift towards higher energies.

A comparison of Figs.~\ref{fig:Radius}(a) and \ref{fig:Radius}(b) indicates that Rashba-Dresselhaus SOC alone has only a negligible effect on the disorder-induced reduction of the state radius within the investigated parameter regime. Nevertheless, it produces a systematic downward shift of the spectrum. This shift is consistent with the modification of the single-particle dispersion by linear-in-momentum spin-orbit coupling, which can displace the dispersion minimum away from zero momentum and lower its minimum energy. 

TE-TM splitting leads to a more pronounced disorder-induced reduction of the state radius, as shown in Fig.~\ref{fig:Radius}(c). Although the low-energy states remain the first to exhibit a substantial decrease in spatial extent, states near the upper spectral boundary subsequently undergo a similar, albeit somewhat weaker, reduction. At large disorder strengths, the states near the center of the displayed spectrum may feature the largest spatial extent. This trend becomes more pronounced when the TE-TM and Rashba-Dresselhaus SOC are present simultaneously, as illustrated in Fig.~\ref{fig:Radius}(d).

Notice that with increasing disorder strength, the states identified as edge states at $\delta=0$ gradually lose both their clear spectral spacing and their extended distributions along the edge. At weak disorder these states remain still identifiable, although their spatial profiles are already modulated by the random potential. At stronger disorder, their radii decrease substantially and they become difficult to distinguish from bulk disorder-localized eigenstates. These observations indicate a crossover from the regime when the only type of localization is near-edge localization due to nontrivial topology of the system to a regime in which disorder-induced localization governs the spatial structure of the eigenfunctions.

\section{\label{sec:Time_evo}Influence of disorder on edge currents}

Having analyzed the eigenvalue problem, we now consider the evolution dynamics governed by the Gross-Pitaevskii model introduced in Eq.~\eqref{eqn:GP_model}. The coupled partial differential equations are solved using the numerical solver PHOENIX~\cite{wingenbach2025phoenix}. To identify the influence of disorder on the edge currents, we deliberately omit nonlinear effects by neglecting both co-polarized and cross-polarized polariton-polariton interactions, i.e., we set $g_c=g_x=0$. The dissipation is included through a small decay parameter with $ \gamma_c=0.0001~\mathrm{ps^{-1}}$, corresponding to a comparatively long polariton lifetime under the convention adopted in Eq.~\eqref{eqn:GP_model}.

To selectively probe the edge-localized modes in the $\Psi_{-}$ component, the system is driven by a continuous-wave coherent pump $E_\pm= E_{0,\pm} \exp(-i\omega t)$ whose frequency is chosen to be resonant with the eigenmode of interest, while polarized pump amplitude $E_{0,-}=0.01~\mathrm{meV\mu m^3}$ and $E_+=0$ is selected such as to excite predominantly the $\Psi_{-}$ component. We consider the TE-TM splitting strength of $ \Delta_{\mathrm{LT}}=0.3~\mathrm{meV\mu m^2}$ and the pump frequency that matches the eigenfrequency of the edge-localized state near $n=206$, i.e., $\omega = 8~\mathrm{ps}^{-1}$.

\begin{figure*}[t]
    \centering
    \includegraphics[width=\linewidth]
    {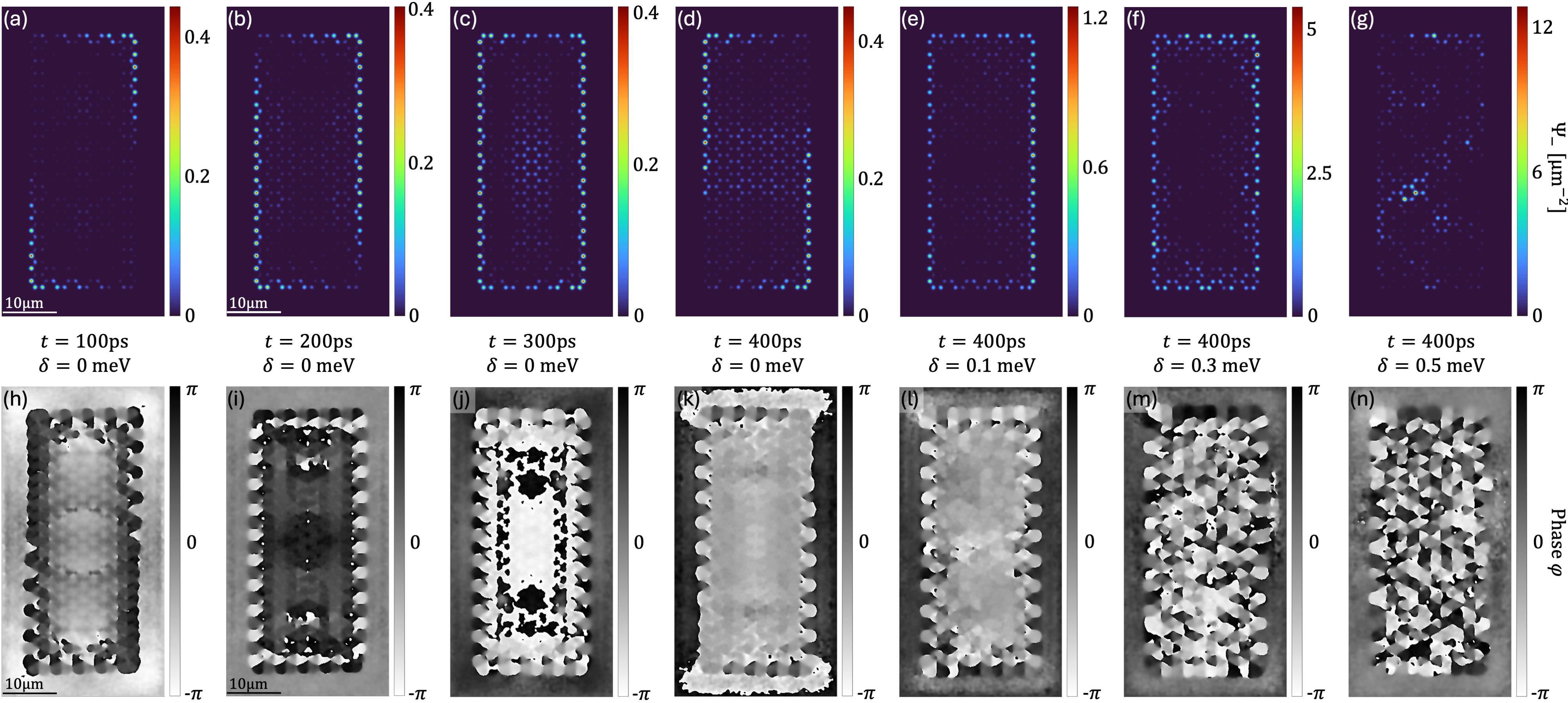}
    \caption{%
        Temporal evolution of the coherently driven edge-localized mode for $\Delta_{\mathrm{LT}}=0.3~\mathrm{meV\mu m^2}$. The density distributions of the $\Psi_-$ component are shown in panels (a-d) for zero disorder strength and in (e), (f) and (g) for disorder strength of $\delta=0.1~\mathrm{meV}$, $\delta=0.3~\mathrm{meV}$ and $\delta=0.5~\mathrm{meV}$, respectively. Panels (h-n) show the corresponding phase distributions.
    }
    \label{fig:time_evo}
\end{figure*}

The time evolution results are shown in Fig.~\ref{fig:time_evo}. Panels (a-d) and (h-k) show the density and corresponding phase distributions, respectively, for a calculation with no disorder $\delta = 0$. At $t=0~\mathrm{ps}$, the system is initialized using a vanishing field. At later times, the initially extended edge distribution evolves into two pronounced density maxima located on approximately opposite sides of the rectangular edge. Between $t=100~\mathrm{ps}$ and $t=400~\mathrm{ps}$, these maxima shift along the edge in the clockwise direction. The density therefore remains predominantly confined to the edge of the structure, while confirming the presence of clear and unidirectional circulation of polaritons along the edge in this topological system. 

So far, the time-dependent dynamics have been analyzed for a perfectly ordered potential landscape. We now introduce the on-site disorder and examine its effect on the edge currents. Figure~\ref{fig:time_evo}(f,m) show snapshots at $t=400~\mathrm{ps}$ of the density distribution and the phase for a disorder strength of $\delta=0.3~\mathrm{meV}$, while panels (g,n) show the corresponding results for a disorder strength of $\delta=0.5~\mathrm{meV}$. For weaker disorders, up to $\delta=0.1~\mathrm{meV}$, see Fig.~\ref{fig:time_evo}(e,l), the density maxima continue to circulate along the edge with only minor perturbations, so in this regime the behavior of the system is similar to that observed in ordered structure. For intermediate disorder strengths, up to approximately $\delta=0.3~\mathrm{meV}$, the dynamics become visibly distorted. The two density maxima are no longer equally pronounced, and the density is preferentially redistributed toward one of them. In addition, the weak density peaks start appearing in the bulk region that form irregular patterns determined by the disorder realization. In this regime the circulation of density maximum along the edge is still visible. For stronger disorder, $\delta\gtrsim0.4~\mathrm{meV}$, the edge-guided character of the dynamics is strongly suppressed. Instead of propagating along the edge, the density becomes concentrated near isolated sites within the disordered potential landscape. These localized density maxima initially change position during the transient evolution over the first few hundred picoseconds, but subsequently approach a quasi-stationary configuration. In this regime, no clear unidirectional motion along the edge can be identified.

To characterize condensate transport along the lattice edge, we calculate the local flow velocity \(\mathbf v_{\mathrm{cond}}\) by dividing the total particle current by the local condensate density, as defined in Eq.~(\ref{eqn:cond_vel}). The current comprises contributions from the kinetic, TE–TM, and Rashba–Dresselhaus terms of the Hamiltonian, given in Eqs.~(\ref{eqn:kin_current})–(\ref{eqn:rd_current}). Here, \(\boldsymbol{\Psi}=(\Psi_+,\Psi_-)^{\mathsf T}\) is the spinor describing the condensate, \(\sigma_x\) and \(\sigma_y\) are Pauli matrices, and \(\mathbf e_x\) is the unit vector in the \(x\) direction. 
\begin{eqnarray}
    \mathbf v_\mathrm{cond} &=& \frac{\mathbf j_\mathrm{kin}+\mathbf j_\mathrm{TETM}+\mathbf j_\mathrm{RD}}{|\Psi_-|^2+|\Psi_+|^2}, \label{eqn:cond_vel}\\
     \mathbf j_\mathrm{kin} &=& \frac{\hbar}{m_\mathrm{eff}}\operatorname{Im}(\boldsymbol{\Psi}^\dagger\nabla\boldsymbol{\Psi}), \label{eqn:kin_current}\\
    \mathbf j_\mathrm{TETM} &=& \frac{2\Delta_{\mathrm{LT}}}{\hbar}\operatorname{Im}\begin{pmatrix}
                                                                                    \boldsymbol{\Psi}^\dagger \sigma_x \partial_x \boldsymbol{\Psi}
                                                                                    + \boldsymbol{\Psi}^\dagger \sigma_y \partial_y \boldsymbol{\Psi} \\
                                                                                    \boldsymbol{\Psi}^\dagger \sigma_y \partial_x \boldsymbol{\Psi}
                                                                                    - \boldsymbol{\Psi}^\dagger \sigma_x \partial_y \boldsymbol{\Psi}
                                                                                    \end{pmatrix},\label{eqn:tetm_current}\\
    \mathbf j_\mathrm{RD} &=& -\frac{2\alpha}{\hbar}\big(|\Psi_+|^2-|\Psi_-|^2\big)\mathbf e_x. \label{eqn:rd_current}
\end{eqnarray}
We calculate the condensate velocity from the time dependent calculations. To do so, the condensate velocity is averaged spatially over a rectangular edge region \(A=[x_{\min},x_{\max}]\times[y_{\min},y_{\max}]\) for each lattice edge, weighted by the instantaneous total density \(n=\boldsymbol{\Psi}^{\dagger}\boldsymbol{\Psi}\). The resulting regional velocity is subsequently averaged in time:
\begin{align}
    \overline{\mathbf v}_A
    =
    \frac{1}{T-t_0}
    \int_{t_0}^{T}
    \frac{
    \displaystyle\int_{x_{\min}}^{x_{\max}}
    \int_{y_{\min}}^{y_{\max}}
    \mathbf j(x,y,t)\,dy\,dx
    }{
    \displaystyle\int_{x_{\min}}^{x_{\max}}
    \int_{y_{\min}}^{y_{\max}}
    n(x,y,t)\,dy\,dx
    }\,dt,
\end{align}
where \(t_0=300\,\mathrm{ps}\) and \(T=1000\,\mathrm{ps}\). For the uniform spatial grid and equally spaced time samples used here, this is evaluated numerically as
\begin{align}
    \overline{\mathbf v}_A
    =
    \frac{1}{N_t}
    \sum_{\ell=1}^{N_t}
    \frac{\displaystyle\sum_{(i,j)\in A}\mathbf j_{ij}(t_\ell)}
    {\displaystyle\sum_{(i,j)\in A}n_{ij}(t_\ell)}.
\end{align}
Spatial averaging is therefore density-weighted, whereas each sampled time contributes equally.

The group velocity of the edge state is obtained from the slope of its dispersion in the corresponding band-structure calculation, as:
\begin{eqnarray}
    v_g &=& \frac{1}{\hbar}\frac{\partial E_\mathrm{edge}}{\partial k_{||}}.\label{eqn:group_vel}
\end{eqnarray}
We compare it with the component of the condensate velocity parallel to the lattice edge, calculated from the time-dependent simulations. To examine the effect of disorder, we track this edge-directed velocity as a function of disorder strength \(\delta\) and compare it with the relevant band gap of the corresponding disordered system. This places changes in the edge-guided dynamics in relation to the energy scale at which disorder can couple the edge state to other states.

\section{\label{sec:BandGap_velocity}Influence of disorder on bandgaps}

To further investigate how disorder affects the formation and dynamics of edge-localized states, we now analyze the band structure of the honeycomb potential. We first consider the fully periodic system and using the honeycomb unit cell of the bulk lattice obtain the band structure that exhibits the characteristic graphene-like Dirac points in the absence of TE-TM splitting. When finite TE-TM splitting is introduced, a gap opens at the Dirac points. However, the unit cell of the bulk lattice contains only two potential wells and is therefore not suitable for representing spatially extended disorder. Assigning different potential depths to the two sites of the unit cell would merely produce a periodically repeated sublattice imbalance rather than a truly disordered potential landscape. Moreover, a fully periodic system cannot be used to investigate edge-localized modes directly, since it has no physical edges.

\begin{figure}[t]
    \centering
    \includegraphics[width=\linewidth]{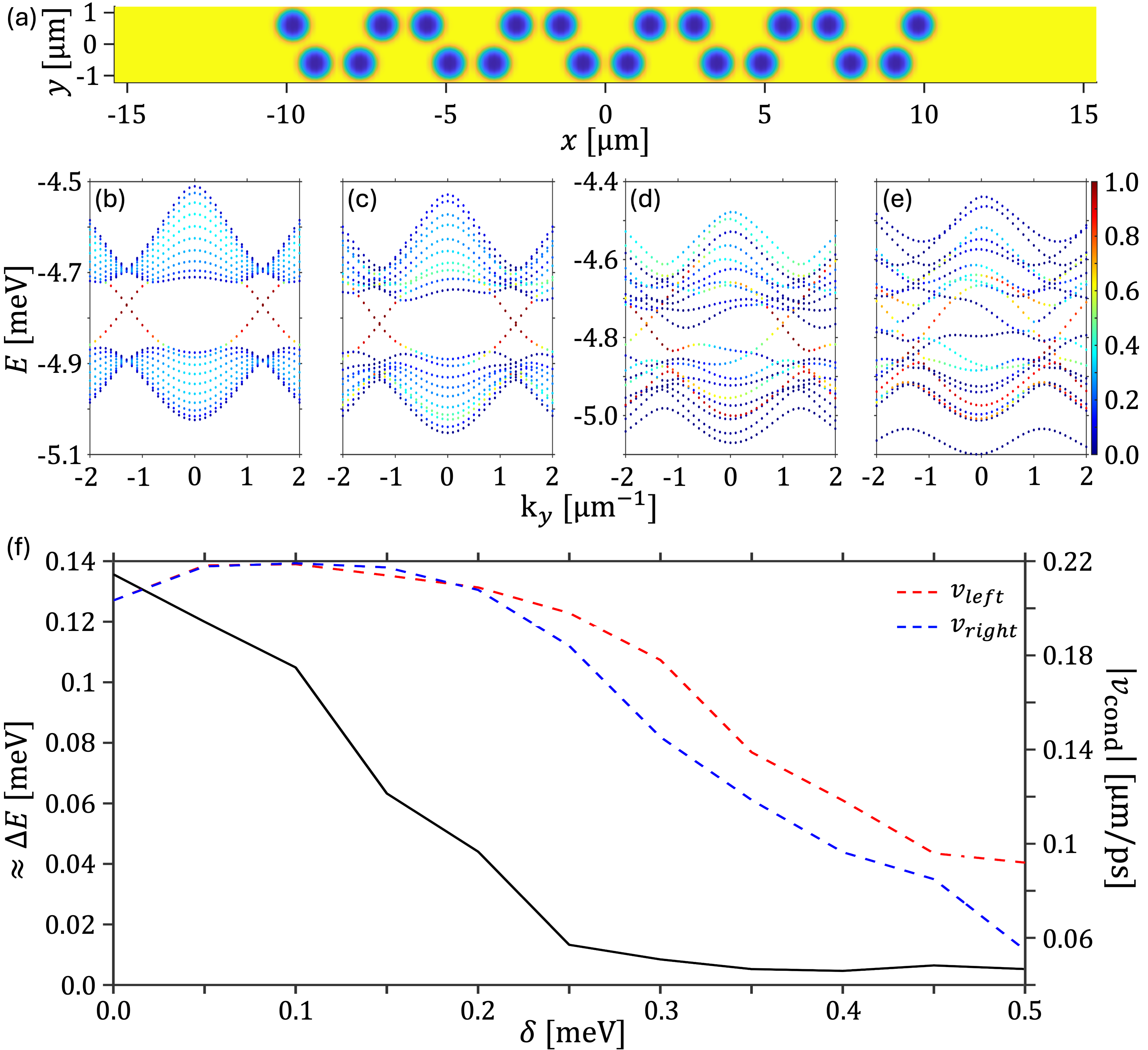}
    \caption{%
        (a) Ribbon hexagonal honeycomb lattice potential with finite length in $x$-direction and periodicity in $y$-direction.
        (b-e) Bandstructure calculated for $y$-periodic ribbon potential with disorder of $\delta\in\{0,0.1,0.3,0.5\}$.
        (f) Disorder dependence of the estimated ribbon band gap and the mean
        condensate velocity along the left and right edges. 
    }
    \label{fig:band_vel}
\end{figure}

We therefore consider a ribbon geometry that is periodic along one direction and finite along the other. Specifically, we impose periodic boundary conditions along the $y$ direction and open boundary conditions along the $x$ direction. This choice yields a $k_y$-dependent band structure while retaining physical boundaries at the two edges of the ribbon. The supercell is chosen to be minimally periodic along $y$, while containing a sufficiently large number of lattice periods along $x$ to separate the two edges. To match the geometry of the finite-system calculations as closely as possible, we use a ribbon consisting of two rows of potential wells along $y$ and 15 potential wells along $x$, together with an additional zero-potential margin of width $4d$ along the finite direction, see Fig.~\ref{fig:band_vel}(a).

Solving the eigenvalue problem for this ribbon geometry yields the one-dimensional band structure $E_n(k_y)$. In the absence of disorder and for non-zero TE-TM splitting, the spectrum exhibits a well-defined bulk gap crossed by two edge state branches that correspond to states localized at the two opposite ribbon boundaries, as can be seen in Fig.~\ref{fig:band_vel}(b). Owing to the chosen lattice termination, these boundaries correspond to zigzag-type edges.

The group velocity along the periodic direction is obtained from Eq.~\eqref{eqn:group_vel}. For the edge-state branches, we estimate this velocity by fitting the dispersion linearly near the center of the crossing. In the disorder-free case, the two edge branches are approximately symmetric, such that the velocities at the two opposite edges have similar magnitudes and opposite signs. This yields $ |v_{\mathrm{g},y}|\approx 0.23~\mu\mathrm{m\,ps^{-1}}$. The resulting value is of the same order of magnitude as the condensate velocity extracted from the corresponding disorder-free simulations of the time evolution. Exact agreement is not expected, since the real-time calculation is performed in a fully finite geometry, whereas the band-structure
calculation assumes translational invariance along the $y$ direction.

Introducing weak disorder perturbs the ribbon bands and reduces the effective bulk gap, see Fig.~\ref{fig:band_vel}(c-e). Nevertheless, in-gap edge-localized states remain visible for small disorder strengths, consistent with the simulations of evolution in which edge-guided motion persists in the weak-disorder regime. Although the gap is reduced, the slope of the edge-state branches, and hence the corresponding group velocity, changes only weakly. For stronger disorder, $\delta\gtrsim 0.4~\mathrm{meV}$, the gap is no longer clearly resolved in the ribbon spectrum. In the same parameter range, the simulations of evolution show a strong suppression of directed motion along the edge.

This correspondence is summarized in Fig.~\ref{fig:band_vel}(f), where the dependence of estimated bandgap on disorder strength $\delta$ is plotted together with the dependence of the absolute mean condensate velocity at the left and right edges on $\delta$. The band gap is estimated after excluding the edge-localized states from the spectrum, according to
\begin{equation}
    E_{\mathrm{gap}}
    \approx
    E_{\min}^{\mathrm{up}}
    -
    E_{\max}^{\mathrm{low}},
\end{equation}
where $E_{\min}^{\mathrm{up}}$ denotes the minimum energy of the upper bulk band and $E_{\max}^{\mathrm{low}}$ the maximum energy of the lower bulk band.

As long as the gap remains open, the mean condensate velocity is approximately constant. When the disorder strength becomes large enough to strongly perturb
the edge-state branches and close, or at least obscure, the spectral gap, the mean condensate velocity decreases substantially. The velocity does not
vanish completely because residual density fluctuations remain present near the boundaries. However, the time-resolved velocity displays enhanced
fluctuations around a reduced mean value, indicating that coherent edge-guided motion is no longer sustained.

These results show that the persistence of directed edge dynamics is correlated with the presence of a resolvable ribbon gap containing edge-localized states. Once disorder becomes comparable to the relevant gap scale, the edge-state dispersion is strongly perturbed and the finite-system dynamics cross over to a disorder-dominated regime in which no clear edge-guided propagation can be identified.

\section{\label{sec:conc}Conclusion}
To conclude, we have studied polariton localization in a finite honeycomb lattice that contains fluctuation on the potential depth. The strength of the disordered fluctuation determines the degree of localization. We also found that TE–TM splitting has an appreciable effect on localization on its own and strongly favors localized states when combined with RD SOC, whose effect in isolation is negligible. The energy band gap in the honeycomb lattice caused by the Zeeman splitting and SOC shrinks as the disorder becomes stronger, leading eventually to the reduction of the group velocity of the corresponding edge currents. This study is conductive to investigating low-threshold polariton lasing, slow light generation, or optical manipulation of polariton localization. The optical manipulation can be achieved by using narrow pump spots focusing on each individual lattice site, such that the potential depth can be varied through the optically injected reservoir. 

\begin{acknowledgments}
The authors gratefully acknowledge a grant for computing time at Paderborn Center for Parallel Computing, PC$^2$. Y.V.K. acknowledges support by the project FFUU-2024-0003 of the Institute of Spectroscopy of Russian Academy of Sciences.

The authors declare no conflicts of interest.
\end{acknowledgments}

\bibliography{apssamp}

\end{document}